\documentclass[a4paper,11pt]{article}

\usepackage{booktabs}
\usepackage{mathrsfs}
\usepackage{lineno}
\usepackage[colorlinks=false]{hyperref}
\usepackage{bm}
\usepackage{graphicx}
\usepackage{amssymb}
\usepackage{amsmath}
\usepackage{tabularx}
\usepackage{natbib}
\usepackage{floatrow}
\usepackage{caption}
\usepackage{multirow}
\usepackage{amsmath}
\usepackage{amsfonts}
\usepackage{amssymb}
\usepackage{xcolor}
\usepackage{subfig}
\usepackage{graphicx,amsmath,bm}
\usepackage[binary-units=true]{siunitx}
\usepackage{array}
\usepackage{authblk}
\usepackage{rotating}
\usepackage{enumerate}
\usepackage{ragged2e}
\usepackage[section]{placeins}

\usepackage[left=15mm,right=15mm,top=1.5cm,bottom=1.5cm,includeheadfoot]{geometry}
\setcitestyle{square,numbers}
\begin{document}
	
	\title{Phaseless Incident Power Density Assessment via Dual-Plane Magnitude-Constrained Field Reconstruction}
	
	\author[1]{Miao~Cao}
	\author[1]{Zicheng~Liu}
	\author[2]{Tongning~Wu}		
	\author[2]{Chen Zhang}
	\author[1]{Xin Li}
	\author[3]{Xiaojun Huang}
	\author[1]{Bo~Qi}

	\affil[1]{\scriptsize School of Electronics and Information, Northwestern Polytechnical University, Xi'an 710029, China}
	\affil[2]{\scriptsize China Academy of Information and Communications Technology, Beijing 100191, China}
	\affil[3]{\scriptsize College of Communication and Information Engineering, Xi’an University of Science and Technology, Xi’an 710054, China}
	\maketitle
	
	\abstract{
		Phaseless assessment of incident power density (IPD) in the millimeter-wave band is challenging because phase-retrieval errors can be amplified by ill-conditioned backward field propagation. This letter proposes a physics-constrained complex-valued learning framework for ultra-near-field IPD assessment using only electric-field magnitudes measured on two parallel planes. An initial complex electric field is estimated through phase retrieval and plane-wave expansion, followed by neural network refinement. Unlike conventional data-driven refinement, the proposed method incorporates electromagnetic forward propagation into network training to enforce magnitude consistency between the reconstructed field and the observations on both measurement planes. Numerical and experimental results demonstrate the feasibility of accurate IPD assessment without direct phase measurements.
		}
	
	\section{Introduction}
	%
	%
	%
	%
	Incident power density (IPD) is an essential metric for assessing human exposure to electromagnetic fields above 6 GHz \cite{63195–1,63195–2,ICNIRP,IEEEC95}. Accurate IPD assessment requires knowledge of the electromagnetic fields in close proximity to the device under test (DUT), where direct measurements are challenging due to probe–DUT interactions \cite{PEPTP,ESR}. Field reconstruction from measurements acquired farther from the DUT therefore provides an attractive alternative \cite{IPD-PWE1,IPD-ISM1}.
	
	Conventional field reconstruction methods, including plane-wave expansion (PWE) and equivalent-source methods, suffer from ill-conditioning when recovering electromagnetic fields in the ultra-near region \cite{IPD-PWE2,IPD-ISM2}. In our previous work \cite{ipd-dl}, classical electromagnetic reconstruction was combined with deep learning to mitigate this ill-conditioning and improve IPD assessment accuracy. However, the approach requires complex-valued electric-field measurements, and accurate phase acquisition remains challenging at millimeter-wave frequencies. Magnitude-only measurements offer an alternative that avoids direct phase acquisition.
	
	Although phase retrieval from magnitude measurements has been extensively investigated \cite{PEPTP,phaseless1,phaseless3,phaseless2,phaseless4,HHO}, phaseless IPD assessment presents an additional challenge beyond phase retrieval itself. Specifically, residual phase errors can be amplified during backward propagation toward the DUT, resulting in inaccurate reconstruction of the localized electromagnetic-field features critical to IPD assessment. Consequently, a field estimate that satisfactorily reproduces the measured magnitudes does not necessarily provide an accurate representation of the electromagnetic fields in the ultra-near region.
	
	To address this challenge, this letter proposes a physics-constrained complex-valued learning framework for phaseless IPD assessment. The proposed method operates on magnitude-only measurements acquired on two parallel planes and learns to compensate for the combined errors arising from phase retrieval and ill-conditioned backward propagation. More importantly, electromagnetic forward propagation is incorporated into network training to constrain the reconstructed complex field using the original magnitude observations on both measurement planes. This allows the learned field refinement to exploit both the statistical prior of simulated electromagnetic fields and the physical relationship between the reconstruction and measurement planes. The proposed method is evaluated through numerical simulations and measurements of fabricated antennas for IPD assessment.
	
	\section{Method}
	\subsection{Phaseless inverse problem}
	
	\begin{figure}[htbp]
		\centering
		\includegraphics[width=5in]{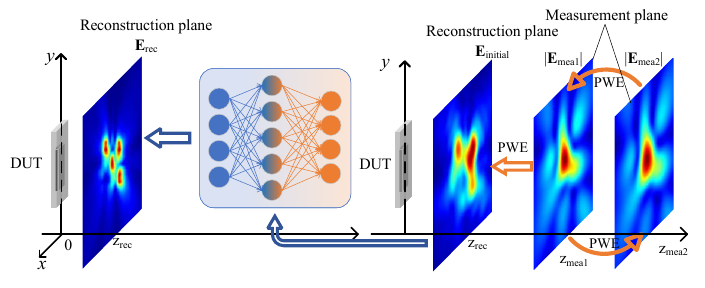}
		\caption{Schematic of the proposed field reconstruction method with phaseless measurement.}
		\label{fig1}
	\end{figure}
	As shown in Fig.~\ref{fig1}, the objective is to reconstruct the complex electric field $\mathbf E_{\mathrm{rec}}$ on the reconstruction plane based on the phaseless measurements $\mathbf E_{\mathrm{mea}}$ on the two planes which are parallel to the reconstruction plane and locate further from the DUT, enabling the assement of peak spatially-average incident power density (psIPD) which is defined as\cite{63195–1}
	\begin{equation}
		\label{eq9}
		\text{psIPD}=	\text{max}\left(\frac{1}{2A}\iint_A||\mathfrak{R}\left[{{\bf{E}}}\times\bf{H}^*\right]||dA\right)
	\end{equation}
	where the averaging area $A$ is set to ${1\mathrm{cm}^{2}}$ or ${4\mathrm{cm}^{2}}$ and the operator $\text{max}(\cdot)$ denotes the maximum spatially averaged value over all possible averaging areas in the region of interests. The operator $\mathfrak{R}(\cdot)$ extracts the real part. \((\cdot)^*\) denotes the complex conjugate operator, and \(\|\cdot\|\) represents the vector norm. Note that the magnetic field \(\mathbf{H}\) is obtained based on the solution of electric field using the method described in \cite{ipd-dl}.
	
	\subsection{Physics-based field initialization}
	The initial solution of $\mathbf E_{\mathrm{rec}}$ is obtained through phase retrieval and backward propagation. For the phase retrieval, a reduced-dimensional Harris hawks optimization (HHO) algorithm \cite{HHO} is utilized to have an initial solution for of the phase of $\mathbf E_{\mathrm{mea1}}$, \emph{i.e.}, the electric field on the measurement plane $z=z_\text{mea1}$. Based on this phase $\hat\varphi _{{\rm{mea1}}}$, the spectrum of fields on the plane of $z=z_\text{mea1}$ is computed and the plane-wave expansion (PWE) method is used to back-propagate the field to the reconstruction plane \cite{LIU}.
	\begin{equation}
		\label{eq4}
		{\mathbf E}_{{\text{rec}}}^{{\text{initial}}} = {{\mathscr{F}}^{ - 1}}\left( {{\mathscr{F}}\left( {\left| {{\mathbf E_{{\text{mea1}}}}} \right|{e^{i{\hat\varphi _{{\rm{mea1}}}}}}} \right){e^{i{k_z}\Delta z}}} \right)
	\end{equation}
	where $\mathscr{F}$ and $\mathscr{F}^{ - 1}$ denote the two-dimensional Fourier transform and its inverse, respectively. $k_z$ is the longitudinal wavenumber, and $\Delta z = \text{z}_\text{mea1} - \text{z}_\text{rec}$.
	
	\subsection{Magnitude-constrained complex-valued learning}	
	\begin{figure}[htbp]
		\centering
		\includegraphics[width=5in]{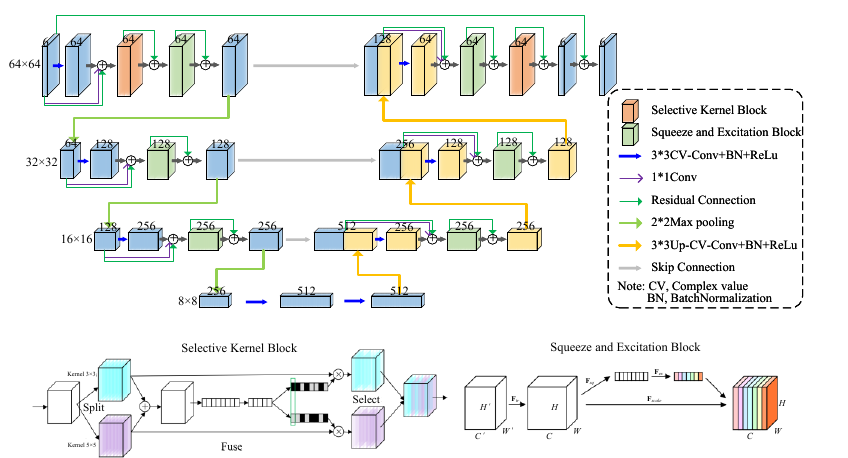}
		\caption{Schematic of the applied CV-SKSE-UNet network.}
		\label{fig2}
	\end{figure}
	
	The solution of $\mathbf E_{\mathrm{rec}}$ is refined by the proposed CV-SKSE-UNet neural network. The network architecture is shown in Fig.~\ref{fig2}, which is built upon an U-net architecture, which takes 
	${\mathbf E}_{{\text{rec}}}^{{\text{initial}}}$ as input and the refined solution as the response. Specifically, an Selective Kernel (SK) block is integrated at the input stage to adaptively balance macro-scale structures and micro-scale details. Squeeze and Excitation (SE) blocks are embedded within the encoder and decoder to suppress noise and emphasize key feature channels. Furthermore, an SK module is deployed prior to the output layer to fuse multi-scale features and refine edge details. Since the electric field is inherently complex-valued, complex-valued convolutions are employed to capture the coupling between the real and imaginary parts. This Complex-Valued Selective Kernel, Squeeze and Excitation UNet (CV-SKSE-UNet) can significantly bolsters the network's capacity for feature representation and high-fidelity reconstruction.
	
	\begin{figure}[htbp]
		\centering
		\includegraphics[width=2in]{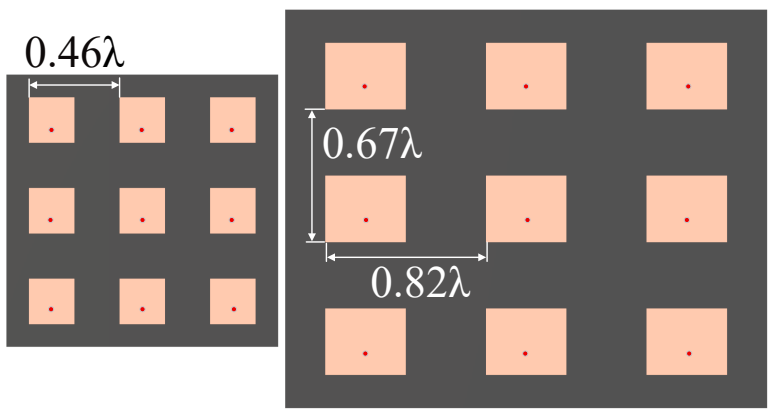}
		\caption{Patch array antenna models.}
		\label{fig3}
	\end{figure}
	
	To improve the generalization capability, a dataset covering diverse electric-field distributions is constructed through full-wave simulations. The dataset consists of two patch array antennas as shown in Fig.~\ref{fig3}, each equipped with nine ports. Each port can be either excited or inactive, resulting in a total of 1024 configurations. The dataset comprises 900 training samples and 124 test samples. Both the input and output of the network have the same dimension of 64$\times$ 64 $\times$6, where the six channels correspond to the real and imaginary parts of the three electric-field components, respectively.
	
	To further improve the prediction accuracy and generalization performance, physical constraints are introduced into the loss function, which is summation of the data-loss term ${L_{{\text{data}}}}$ and the physical-loss term ${L_{{\text{physics}}}}$, \emph{i.e.},
	\begin{subequations}
		\begin{align}
			&L_\text{total}=L_\text{data}+\alpha L_\text{physics}\\
			&L_\text{data}=\frac{1}{N}\sum_{i=1}^N\left\|{\mathbf{E}}_{{\text{rec,}i}}^\text{pre}-\mathbf{E}_{{\text{rec,}i}}^\text{sim}\right\|^2\\
			&L_{{\text{physics}}} = \frac{1}{N}\sum\limits_{i = 1}^N\sum\limits_{j = 1}^2{{\left( {\left| {{{{{\bf{M}}_{{\text{mea}j}}}{\mathbf{E}}_{{\text{rec,}i}}^\text{pre}}}} \right| \text{-} \left| {{{{{{\bf{E}}_{{\text{mea}}j,i}}}}}} \right|} \right)}^2}
		\end{align}
	\end{subequations}
	${\bf{M}}_{\text{mea}{j}}$ denotes the forward propagation matrices that map $\mathbf E_{\mathrm{rec}}$ to the field solution on the two measurement planes. The data loss provides a statistical prior for recovering near-field features that are poorly observable on the measurement planes. However, a purely data-driven refinement does not explicitly ensure that the predicted field is compatible with the original measurements. To address this limitation, the physics-based loss projects the reconstructed complex field back onto both measurement planes through electromagnetic forward propagation and penalizes discrepancies in the observable field magnitudes. 
	\begin{figure}[htbp]
		\centering
		\includegraphics[width=3.5in]{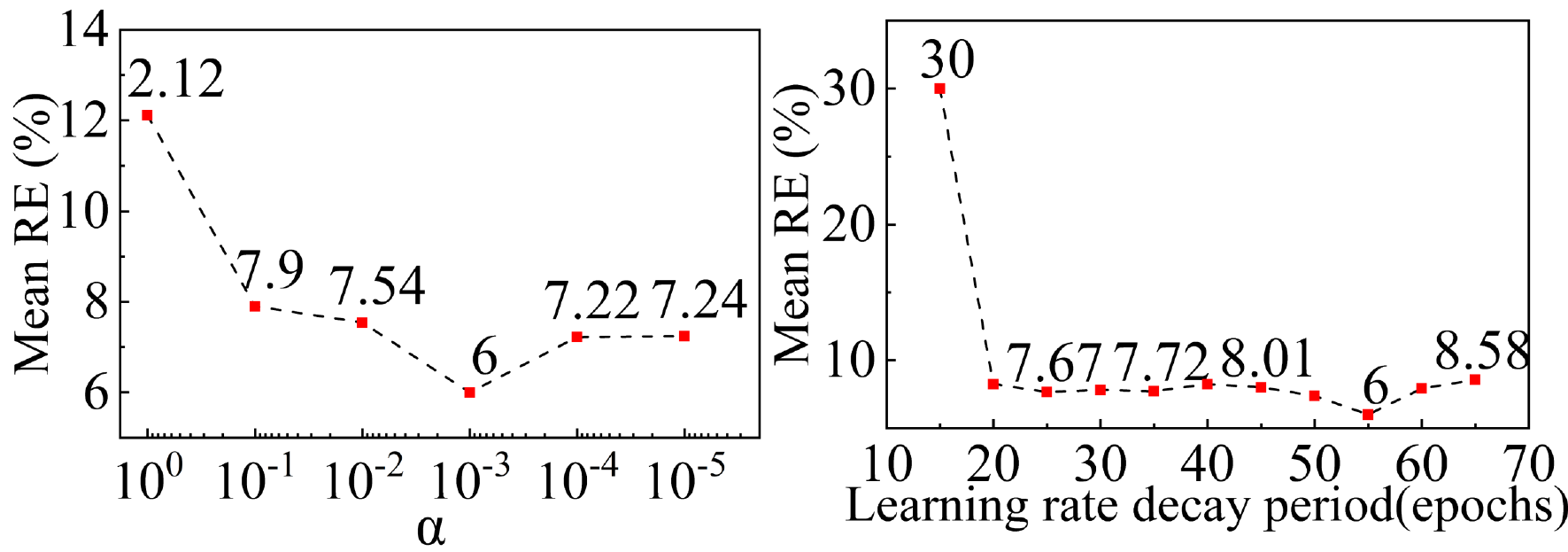}
		\caption{Mean relative error (RE) under different settings of (left) physics-based loss weight $\alpha$ and (right) learning rate decay period.}
		\label{alpha and LRDP}
	\end{figure}
	The networks are trained using the Adam optimizer with the initial learning rate $0.001$, batch size  16, and 65 epochs. 	$\alpha$ is set as $0.001$ and the learning rate is halved after 55 epochs following the observations in Fig.~\ref{alpha and LRDP}.
	
	\section{Results and discussion}
	Unless otherwise specified, all analyses are conducted at 30 GHz, with the reconstruction and measurement planes covering the same 100 mm × 100 mm region in the $\textit{xy}$-plane. The number of sampling points and the sampling interval are 64 × 64 and 0.15873 mm, respectively. The reconstruction plane is located 2 mm from the DUT. The neural network solvers is trained on a computer configured with 3.20 GHz processor, 128 GB of memory, and NVIDIA GeForce RTX 4090 graphics card. Relative error (RE) is used to quantify the reconstruction accuracy and defined as 
	
	\begin{equation}
		\label{eq10}
		{\text{RE}}(\% ) = \frac{{{{\left\| {\left| {{\bf{E}}_{{\text{rec}}}^\text{pre}} \right| - \left| {{\bf{E}}_{{\text{rec}}}^\text{ref}} \right|} \right\|}_2}}}{{{{\left\| {\left| {{\bf{E}}_{{\text{rec}}}^\text{ref}} \right|} \right\|}_2}}} \times 100
	\end{equation}
	
	\begin{equation}
		\label{eq11}
		{\text{RE}}({\text{dB}}) = 10\log \left( {\frac{{{\text{psIP}}{{\text{D}}^\text{pre}}}}{{{\text{psIP}}{{\text{D}}^\text{ref}}}}} \right)
	\end{equation}
	where the superscript ``pre" denotes the predicted solution and “ref” being the reference one.
	
	\subsection{Influence of the measurement-plane separation}
	\begin{figure}[htbp]
		\centering
		\includegraphics[width=2.5in]{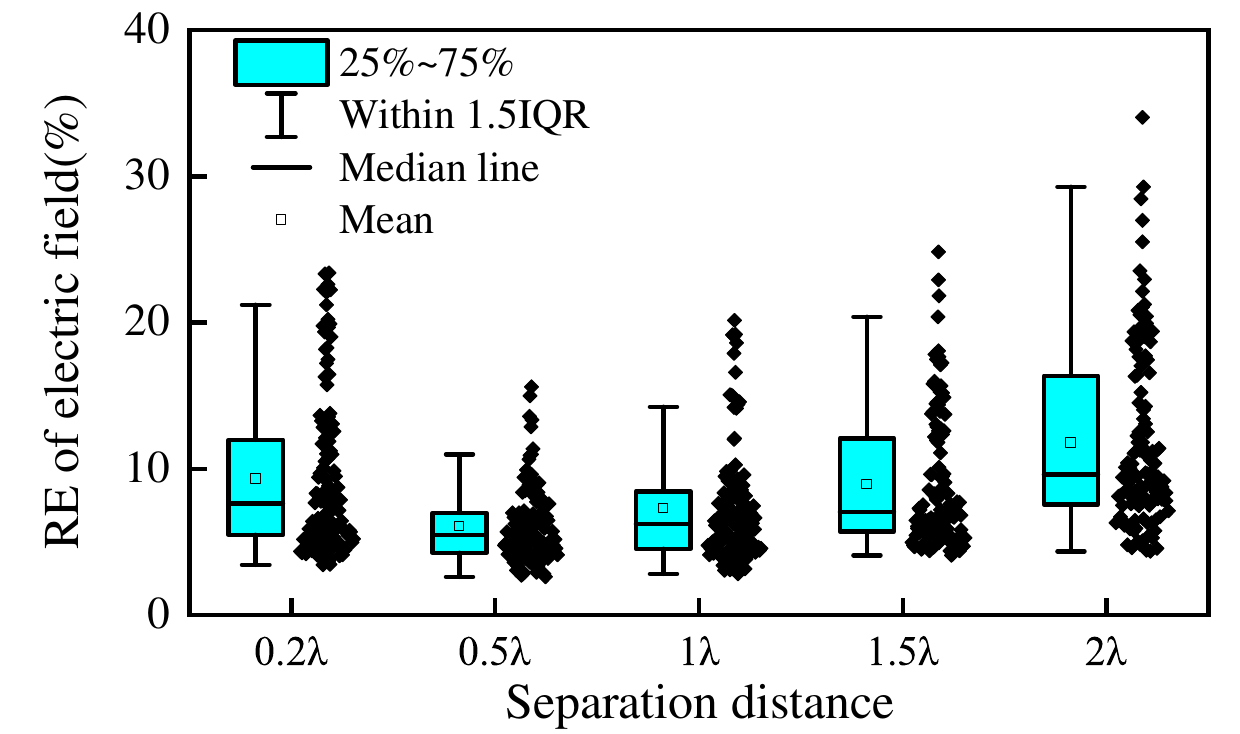}
		\caption{Statistical distributions of electric-field reconstruction errors for different measurement-plane separations.}
		\label{boxplot}
	\end{figure}
	The separation distance between the two measurement planes affects the phase retrieval performance \cite{distanceinfluence} and then optimized by fixing the first measurement plane at a distance of 22 mm from the DUT and varying the separations distance between the two measurement planes as 0.2$\lambda$, 0.5$\lambda$, 1.0$\lambda$, 1.5$\lambda$, and 2.0$\lambda$, where $\lambda$ is the wavelength. Fig.~\ref{boxplot} illustrates that both the median and the variance of  RE decrease as the separation distance increases from 0.2$\lambda$ to 0.5$\lambda$, but gradually increase as the distance increases further. Closely spaced measurement planes provide limited diversity in the observed magnitude distributions, making phase retrieval more ambiguous. Conversely, excessive separation may increase information loss associated with field propagation and finite-aperture truncation. A separation of 0.5$\lambda$ provides the lowest reconstruction error among the configurations investigated and is adopted in the subsequent analysis.
	
	\subsection{Effectiveness of physics-constrained learning}
	
	\begin{figure}[htbp]
		\centering
		\includegraphics[width=5in]{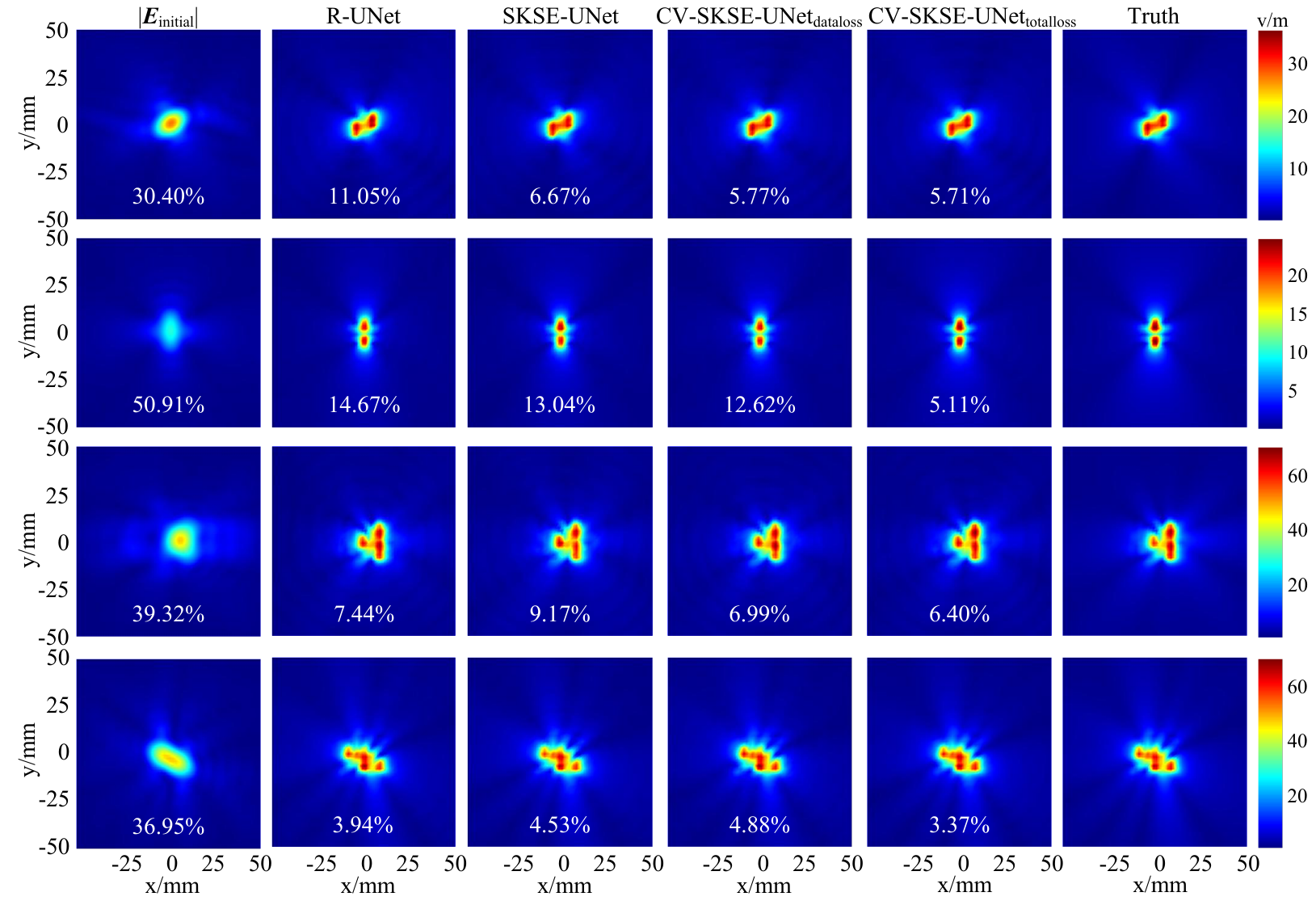}
		\caption{Reconstructed electric-field amplitude distributions with different nets.}
		\label{E for test dataset v}
	\end{figure}
	\FloatBarrier
	
	\begin{figure}[htbp]
		\centering
		\includegraphics[width=2.5in]{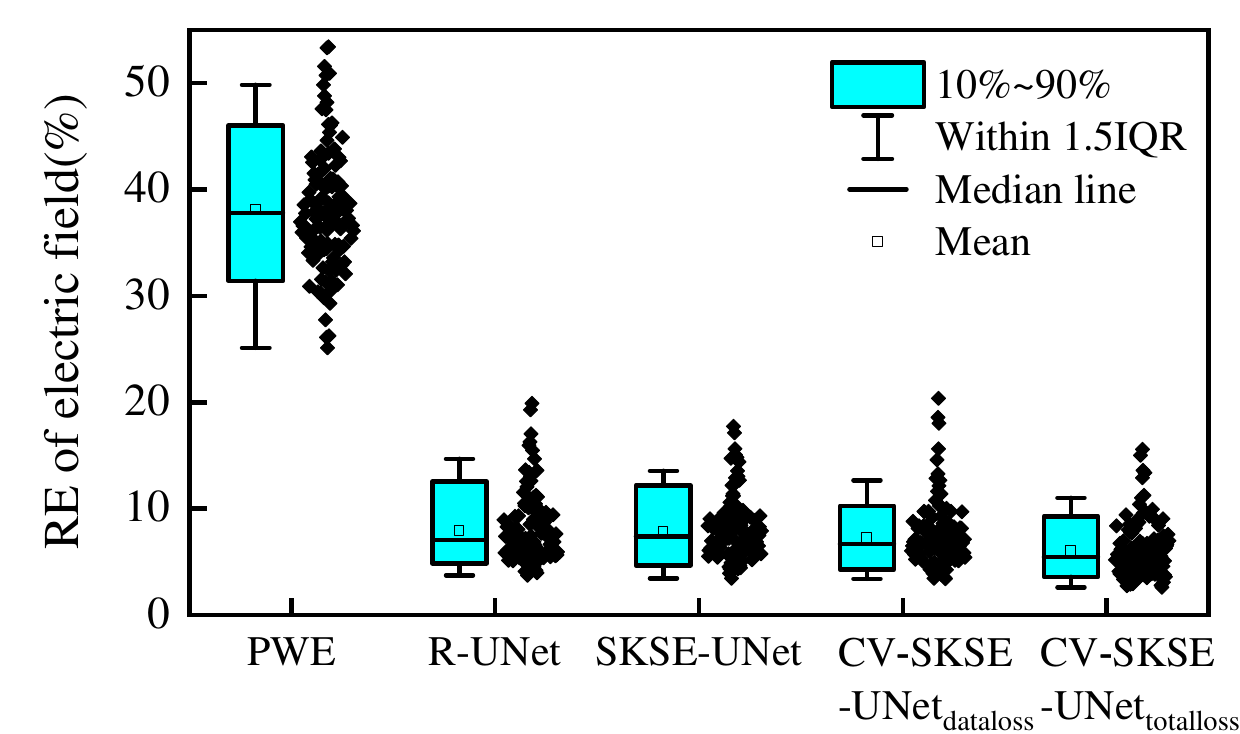}
		\caption{Boxplots of electric-field reconstruction errorswith different nets.}
		\label{netboxplot}
	\end{figure}
	\FloatBarrier
	
	The contributions of complex-valued convolutions and physics-constrained learning are investigated in Fig.~\ref{E for test dataset v} and \ref{netboxplot}. As shown in Fig.~\ref{E for test dataset v}, the initial fields obtained through phase retrieval and PWE exhibit blurred spatial patterns and fail to accurately reproduce localized field peaks. Neural network refinement substantially alleviates these distortions, recovering localized field features critical to IPD assessment. 
	
	The statistical results in Fig.~\ref{netboxplot} show that the mean RE decreases from 38.1\% for the initial fields to 7.9\% for R-UNet and 7.8\% for SKSE-UNet. Introducing complex-valued convolutions further reduces the mean RE to 7.2\% through structured joint processing of the real and imaginary field components. More importantly, incorporating dual-plane magnitude consistency into network training reduces the mean RE from 7.2\% to 6.0\%, while narrowing the error distribution. 
	
	To investigate whether the reconstructed fields provide sufficient accuracy for IPD assessment beyond the reconstruction plane, the IPD is evaluated at distances of 2, 5, 10, and 50 mm, following IEC/IEEE 63195-1 \cite{63195–1}. The corresponding mean psIPD errors over the test dataset are 0.2274, 0.1995, 0.1924, and 0.2013 dB, respectively.
	
	\subsection{Generalization and applicability}
	\begin{figure}[htbp]
		\centering
		\includegraphics[width=4in]{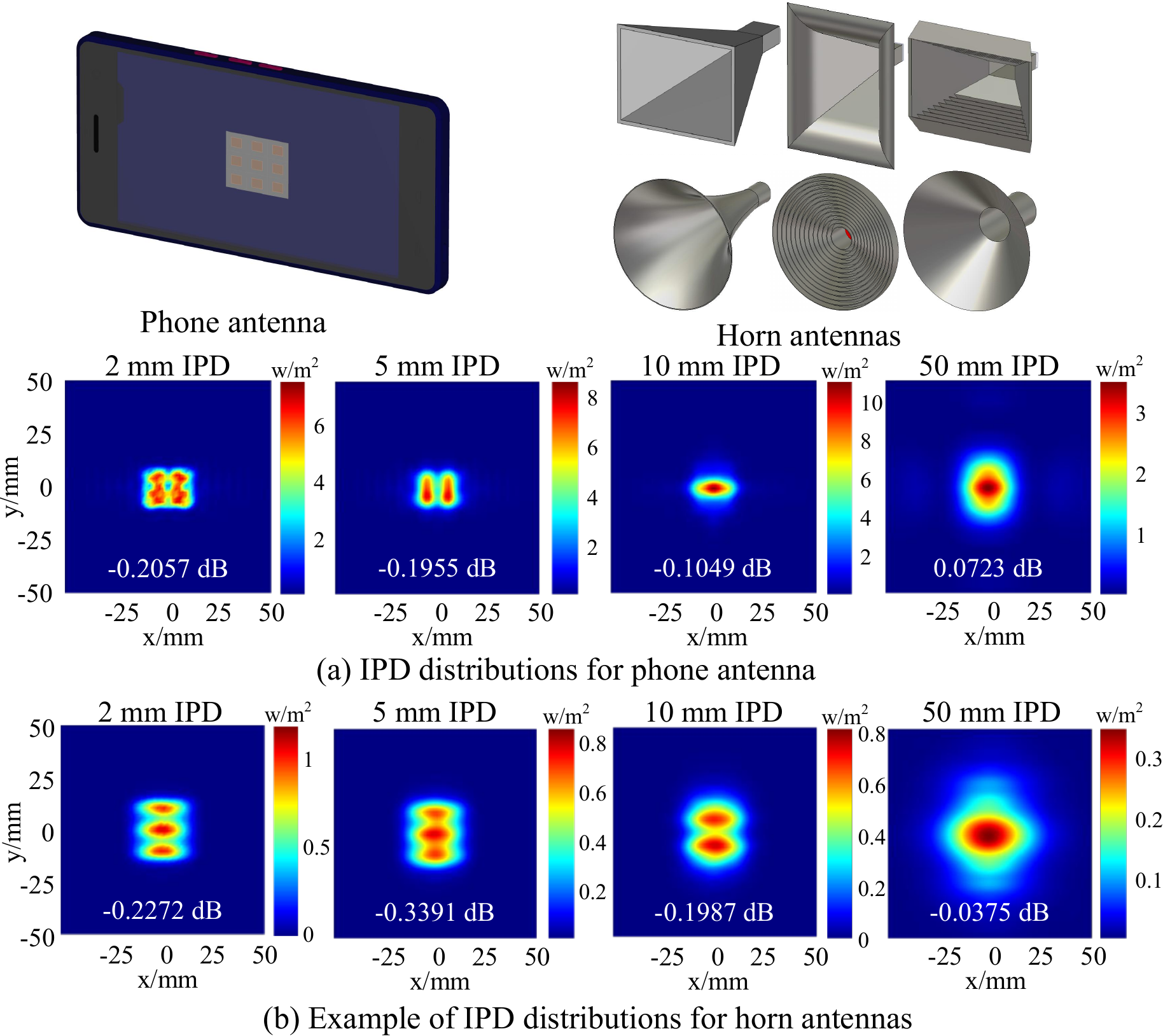}
		\caption{Generalization tests with phone antenna and horn antennas.}
		\label{GeneralizationTest}
	\end{figure}
	\FloatBarrier
	
	To examine the generalization capability of the proposed model beyond the antenna configurations used for training, a patch antenna integrated into a mobile phone is considered, as shown in Fig.~\ref{GeneralizationTest}. Without retraining, the model trained on the patch array dataset is applied to this unseen antenna configuration. Despite the change in the radiating environment introduced by the mobile phone structure, the reconstructed fields enable accurate IPD assessment at distances of 2, 5, 10, and 50 mm (Fig.~\ref{GeneralizationTest}(a)), with a maximum absolute psIPD error of 0.2057 dB. These results suggest that the learned field refinement is not restricted to the specific antenna configurations represented in the training dataset.

	To further investigate the applicability of the proposed framework to antennas with substantially different radiation characteristics, a separate dataset of 817 horn antenna configurations is generated by varying their geometrical parameters, as illustrated in Fig.~\ref{GeneralizationTest}, with 730 samples for training and 87 for testing. The same network architecture and physics-constrained training strategy are retained, with the number of epochs, batch size, and learning rate decay period adjusted to 130, 32, and 110, respectively. As shown in Fig.~\ref{GeneralizationTest}(b), the maximum absolute psIPD error for the representative horn antenna is 0.3391 dB across the four evaluation distances. 
	
	\subsection{Experimental validation}
	
	\begin{figure}[htbp]
		\centering
		\includegraphics[width=5in]{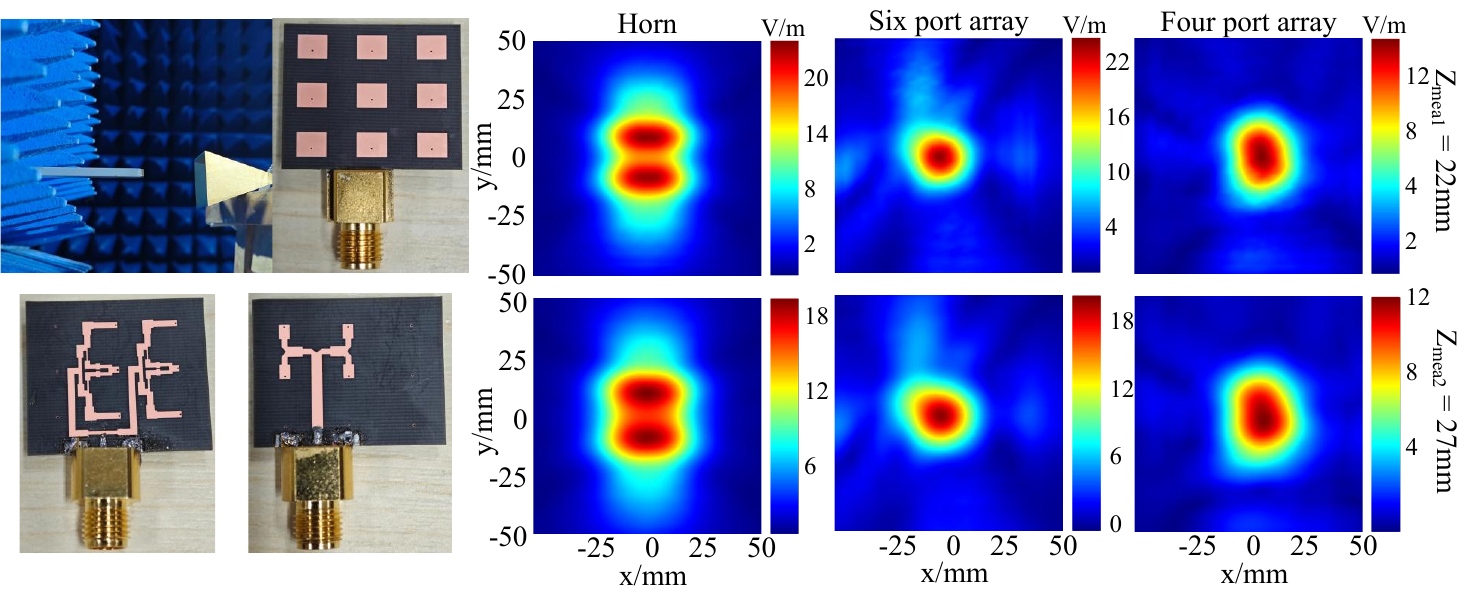}
		\caption{Antennas used for testing and the corresponding measured fields.}
		\label{E for exp}
	\end{figure}
	
	To investigate the practical feasibility of IPD assessment without direct phase measurements, three antennas were fabricated and experimentally tested at 30 GHz: a reference horn antenna specified in IEC/IEEE 63195-1 and two patch array antennas with six and four excited ports, respectively. The measured electric-field magnitude distributions on two parallel planes at $z_\text{mea1}$ = 22 mm and $z_\text{mea2}$ = 27 mm are presented in Fig.~\ref{E for exp}. Only the magnitude information is used as input to the proposed reconstruction framework.
	
	\begin{figure}[htbp]
		\centering
		\includegraphics[width=5in]{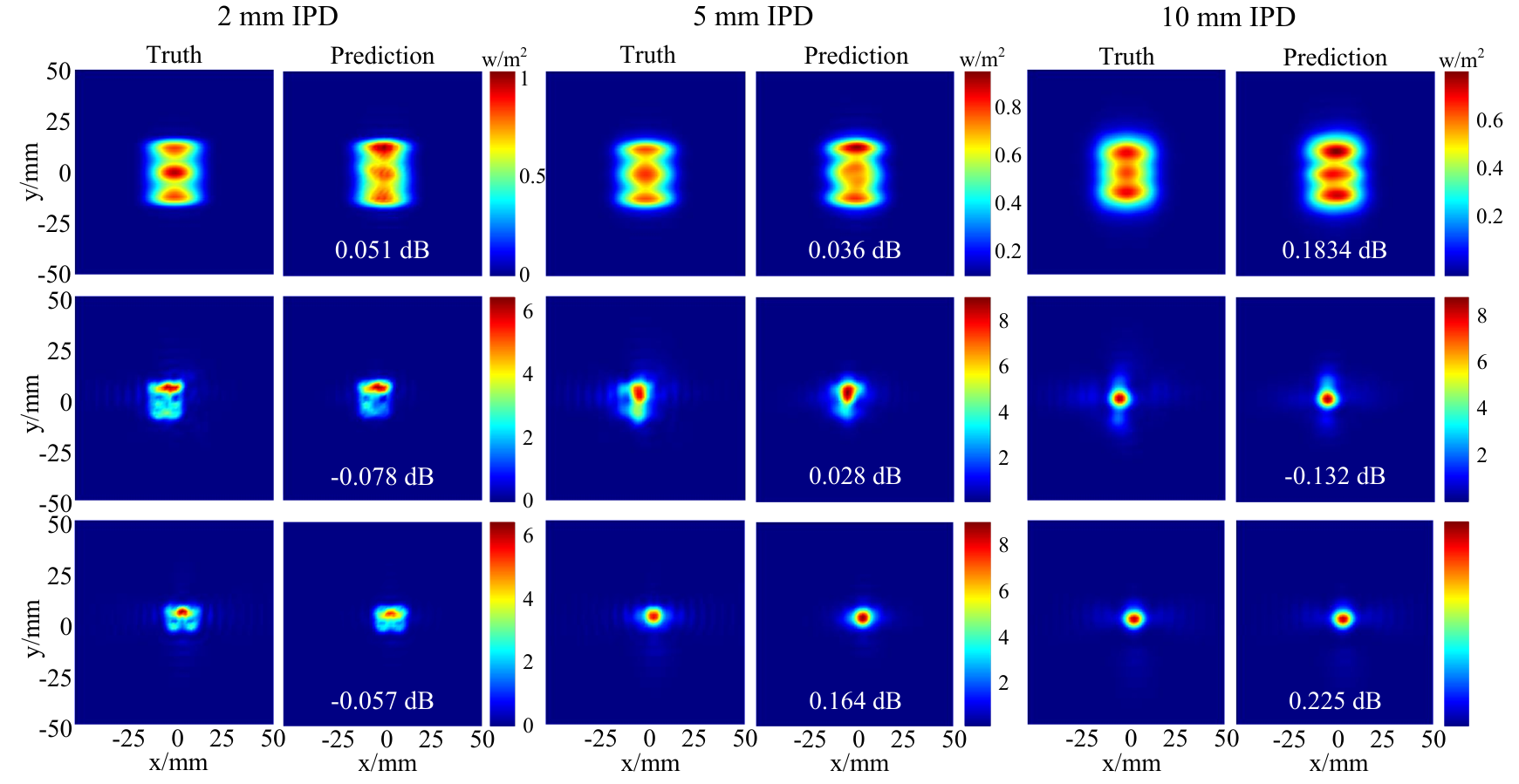}
		\caption{The evaluated IPD distributions for the test antennas.}
		\label{expIPD}
	\end{figure}
	
	Fig.~\ref{expIPD} compares the reconstructed and reference IPD distributions at evaluation distances of 2, 5, and 10 mm. Despite the absence of measured phase information and the considerable backward propagation distance, the reconstructed IPD distributions closely reproduce the reference spatial patterns and peak locations. Across the nine evaluation cases, the mean and maximum absolute psIPD errors are 0.106 and 0.225 dB, respectively. These experimental results demonstrate that accurate ultra-near-field IPD assessment can be achieved from magnitude-only measurements acquired farther from the DUT.
	
	\section{Conclusion}
	
	A physics-constrained complex-valued learning framework has been proposed for phaseless IPD assessment from dual-plane electric-field magnitude measurements. By incorporating magnitude consistency into network training, the method mitigates reconstruction errors associated with phase retrieval and ill-conditioned backward propagation. At 30 GHz, the proposed method achieves a mean electric-field magnitude reconstruction error of 6.0\%, while validation using measured fields from three fabricated antennas yields a maximum absolute psIPD error of 0.225 dB. These results demonstrate the feasibility of accurate ultra-near-field exposure assessment without direct phase measurements.
	\vspace{-1em}
	\bibliographystyle{unsrt}
	\bibliography{ref}
\end{document}